\documentclass[
               ]{jacow}

\usepackage[english]{babel}

\begin{document}

\title{Returning \NoCaseChange{European XFEL} to user operation after the 2025 long shutdown}

\title{Returning \NoCaseChange{European XFEL} to user operation after the 2025 long shutdown \thanks{Work supported by operation funds of European XFEL}}

\author[1]{M. Scholz\thanks{matthias.scholz@desy.de}}
\author[1]{W. Decking}
\affil[1]{Deutsches Elektronen-Synchrotron DESY, Hamburg, Germany}

\maketitle

\begin{abstract}
    Following the long installation and maintenance period in the second half of 2025, the European XFEL accelerator complex was successfully recommissioned and returned to user operation. During the shutdown, numerous modifications and upgrades were implemented across the accelerator and associated infrastructure, including improvements to the cryogenic system, the injector and the undulator beamlines, to name just a few.
    The restart phase required coordinated recommissioning and optimization efforts to restore stable operation of the new electron source, the superconducting linac and the FEL beamlines.
    Despite the large number of hardware and software changes introduced during the shutdown, the facility successfully recovered its previous performance. In several operational aspects, FEL performance already exceeded the levels achieved before the shutdown.
    This contribution summarizes the major facility modifications performed during shutdown, the recommissioning strategy, the challenges encountered during startup, and the operational performance achieved during the first months after restart. 
\end{abstract}

\section{INTRODUCTION}
\begin{figure*}[!htb]
  \includegraphics[width=17cm]{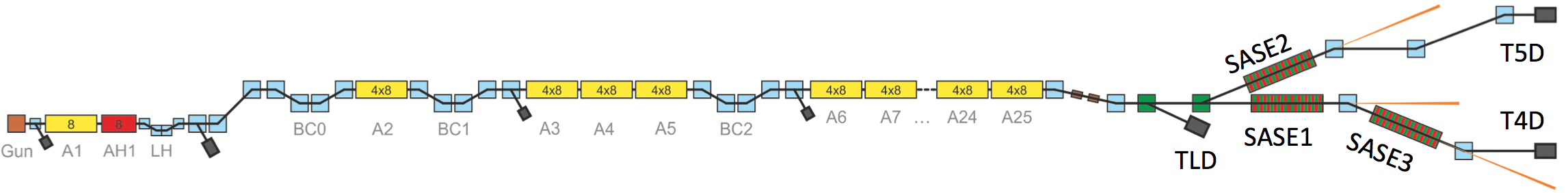}
  \caption{Schematic overview of the European XFEL. The injector including the electron gun, the first cryogenic \qty{1.3}{\giga\hertz} acceleration module as well as the third harmonic RF-module are depicted on the left hand side. The next section contains the linac as well as the bunch compressors, followed by the collimation part and the beam distribution section. Finally the undulator beamlines are presented on right hand side.}
  \label{xfel_layout}
\end{figure*}

The European XFEL is a superconducting linac-based \cite{tesla} X-ray free-electron laser facility providing hard and soft X-ray radiation to several scientific instruments. It delivers X-rays from 0.25 to up to 30 keV out of 3 SASE undulators \cite{tdr, tesla}. A schematic layout is shown in Fig.~\ref{xfel_layout}. The linac operates in 10 Hz pulsed mode and can deliver up to 2700 bunches per pulse.
The electron beam can be distributed to the three different undulator beamlines within a pulse \cite{FEL19_TUA01, FEL19_WEP008}. The European XFEL facility is being realized as a joint effort by 12 European countries. European XFEL's accelerator and major parts of the infrastructure are contributed by DESY.

Since the first lasing and the start of user operation in 2017, the facility has been operated as a user facility while its performance, available photon-energy range and special operating modes have been continuously extended.
In 2025, a long shutdown period was used for installation, maintenance and upgrade work in many parts of the facility complex. For the first time since the start of facility operation, the superconducting linac was warmed up and cooled down again, and several systems had to be recommissioned before electron beam operation could resume. Returning the facility to user operation required partial recommissioning, with the aim of restoring the previous performance of the facility. 
After the technical recovery of the cryogenic system and the superconducting linac, electron beam transport and beam-based alignment were reestablished. 
This contribution briefly summarizes the relevant shutdown work, the restart of the linac, the beam-based alignment and the subsequent restart with FEL lasing. Operational issues encountered during the recommissioning phase are discussed together with the performance achieved in time for the first user run afterwards. 

\section{The Long Installation and Maintenance Period}
The extended shutdown in 2025 was formally referred to as the Long Installation and Maintenance Period, for which the abbreviation LIMP was quickly adopted in daily use.
Despite its slightly unfortunate connotation, the convinient acronym served as a useful reminder of the goal: returning the facility to stable, high-performance FEL operation without any sign of limping.

\subsection{Why a long shutdown?}
The long shutdown was required to perform the periodic safety-valve inspections of the cryogenic system, which are mandated by the applicable pressure-vessel regulations at intervals of ten years. This requirement defined the overall schedule of the shutdown.

\subsection{What was changed}\label{subsec:installation}
The following was changed during the Long Installation and Shutdown Period \cite{ref:desy-accelerators-annual-report-2025, ref:euxfel-annual-report-2025}: 
\begin{itemize}
    \item Cryogenic system: inspection of safety valves and upgrade to a two-valve system that allows further inspections without warming up of the linac.
    \item Electron source: upgrade to the Gun~5 series \cite{ref:gun5-fel26, ref:lband-gun-desy}. The new gun incorporates an improved cell shape, extended cooling, an RF pickup, modifications of the cathode plane, a new cathode contact spring, a double RF coupler, and a new solenoid mover. These changes support RF pulse lengths of up to \qty{800}{\micro\second}, a significant improvement over the previous \qty{600}{\micro\second}. 
    \item Upgrade of the hard X-ray undulator beamline SASE2 in preparation for a future superconducting undulator \cite{ref:scu-overview-ipac26, ref:scu-activities-frontiers}. This includes an extension of the undulator lattice plus the installation of all necessary infrastructure. 
    \item Installation of the STERN experiment for THz generation downstream the SASE2 undulator beamline \cite{ref:stern-ipac26}.
    \item Installation of a passive streaker in the north branch of the EuXFEL accelerator \cite{ref:passive-streaker-prab}, downstream the soft X-ray beamline SASE3.
    \item Installation of an optical delay line in the soft X-ray beamline SASE3, which adds more flexibility delaying FEL pulses generated in the first and second half of the undulator. 
    \item The hard X-ray beamline SASE1, was equipped with all necessary installations for hard X-ray self-seeding \cite{ref:hxrss-sase2-sase1-fel26}. 
    \item Additional magnetic chicanes were installed in order to have more possibilities to modify the longitudinal phase space of the electron bunches.
    \item Cryogenic preparation for installation of future superconducting CW gun in the injector building. 
    \item Furthermore, an extended maintenance and refurbishment of infrastructures and technical sub-systems took place. 
\end{itemize}

\section{Restart after the LIMP}
\subsection{Warm up, cool down and restart of the Linac}
\begin{figure}[!htb]
   \centering
   \includegraphics*[width=.9\columnwidth]{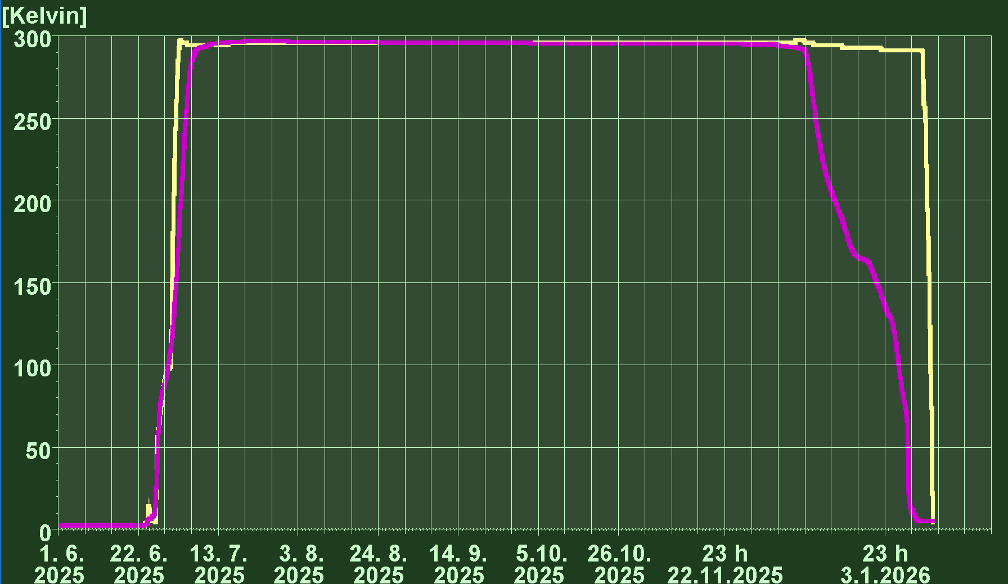}\qquad%
   \caption{Temperature evolution during the warm-up and cool-down of the linac The yellow line represents the temperature curve of the injector, the magenta line the development of the linac temperature.}
   \label{fig:linac_temperature}
\end{figure}

For the first time since the start of facility operation, the superconducting linac was warmed up and cooled down again. This was required for the cryogenic-system work described above. The thermal cycle was planned carefully to minimize stress on the components and to ensure a reliable return to operation. Figure~\ref{fig:linac_temperature} shows the temperature evolution during the process. Both the warm-up and cool-down were completed successfully and within the expected time.

Restarting the RF system after the LIMP was well organized and executed. A detailed report can be found in \cite{ref:rf-recommissioning-ipac26}. The total time for ramping up, calibrating and cavity tuning took less time than originally anticipated. The maximum electron beam energy of \qty{17.5}{\giga\electronvolt} could be reached again. 

\subsection{Injector re-commissioning}
\begin{figure}[!htb]
   \centering
   \includegraphics*[width=.9\columnwidth]{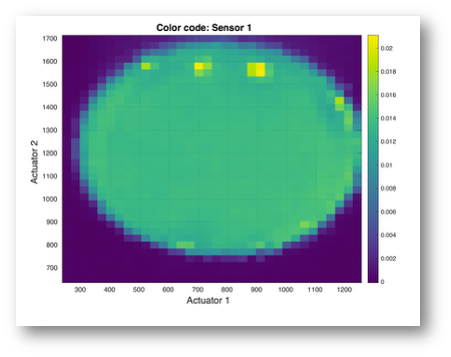}
   \caption{First QE-map of the new Cs$_2$Te-coated cathode in Gun~5, measured after the LIMP. The coated area has a diameter of \qty{5}{mm} and meets the expected homogeneous QE-distribution across the surface, apart from three spots in the upper part of the image. These spots have no impact on accelerator operation, since the injector laser is positioned below and has a diameter of only \qty{1}{mm}.}
   \label{fig:cathode}
\end{figure}

The installation of Gun~5 introduced significant modifications to the injector and therefore required a comprehensive recommissioning effort. After successful conditioning of the new gun, the first electron beam was generated in early January 2026. The Cs$_2$Te coating was homogeneous and provided the expected quantum efficiency, as shown by the QE map in Fig.~\ref{fig:cathode}.

\begin{figure}[!htb]
   \centering
   \includegraphics*[width=.9\columnwidth]{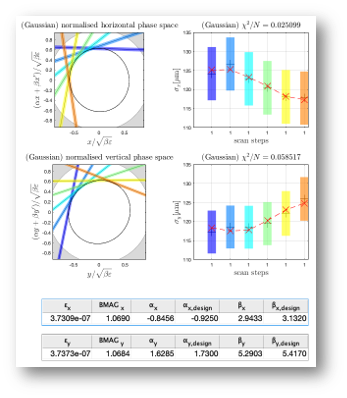}
    \caption{Injector emittance measurements. The plots on the left show the horizontal (top) and vertical (bottom) phase space, normalized to the design Twiss parameters. The plots on the right show the corresponding beam-size measurements from the multi-quadrupole scans. The table summarizes the measured normalized emittances and Twiss parameters.}
   \label{fig:beam_optics}
\end{figure}

The injector again reached a normalized emittance of \qty{0.37}{\milli\meter\milli\radian} at a bunch charge of \qty{250}{\pico\coulomb}, matching the pre-LIMP performance. Figure \ref{fig:beam_optics} displays the results of an emittance measurements in the injector. The matching-quadrupole settings used before the LIMP provided good starting conditions for optics optimizations. This indicated that the Gun~5 setup closely reproduced the previous configuration. 

\subsection{Beam Based Alignment}
The beam-based alignment (BBA) of the undulator beamlines follows a three-step strategy developed from operational experience at the European XFEL \cite{XFEL_undulator, ref:bba-paper}. First, an electron beam based alignment (eBBA) is performed, as commonly used at other FEL facilities \cite{ref:bba-undulator-fel19, BBA_SLAC, BBA_PAL, BBA_XFEL}. For this procedure, the electron beam is transported through the undulator sections at different energies while the quadrupole magnetic fields are kept constant. 

\begin{figure}[!htb]
   \centering
   \includegraphics*[width=.9\columnwidth]{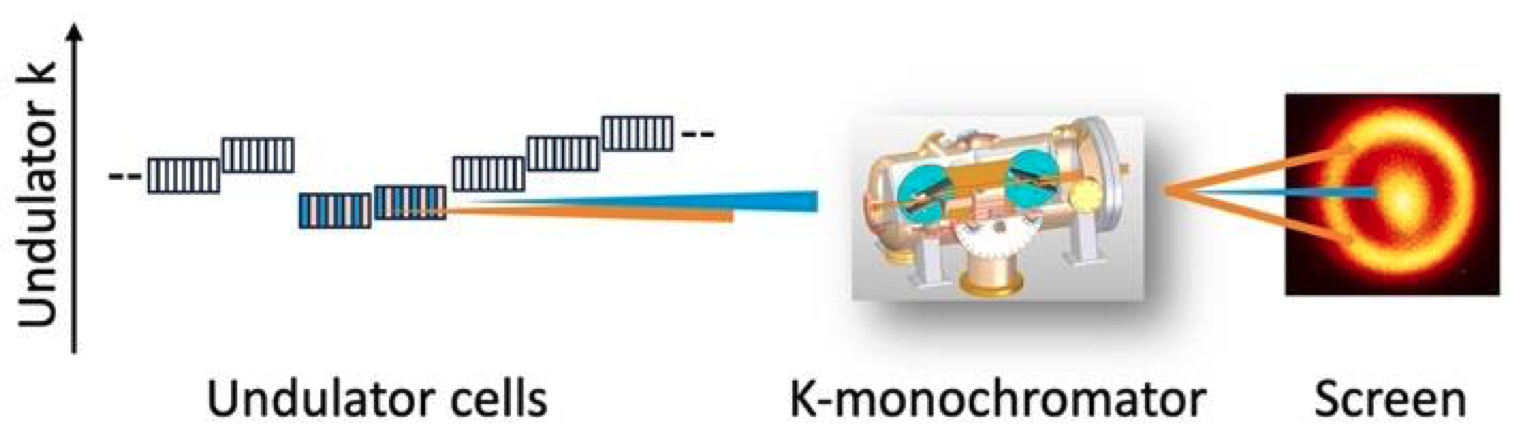}
   \caption{Schematic layout of the pBBA setup used to determine the pointing of individual undulator cells. The narrow-bandwidth monochromator selects radiation close to the optical axis, and a sensitive screen and camera system records its position.}
   \label{fig:k-mono}
\end{figure}

In the second step, photon beam based alignment (pBBA) uses the spontaneous radiation from individual undulator cells. Its pointing is measured after transport through a narrow-bandwidth monochromator with a sensitive screen and camera system. Figure~\ref{fig:k-mono} shows the setup schematically. If the radiation from a cell points in a different direction, the upstream quadrupole magnet is moved transversely to correct the pointing. 

The final step is the Sliding Window Optimization (SWO). In this procedure, only a few undulator cells are closed to reach a photon pulse energy of about \qty{100}{\micro\joule}. The trajectory in this section is optimized with respect to pulse energy. Afterwards, the window of closed cells is moved downstream and the procedure is repeated, while preserving the trajectory and pointing established upstream. 

This alignment procedure was carried out for the EuXFEL undulator beamlines after the LIMP. While SASE1 and SASE3 could be aligned within the typical time, more difficulties were encountered in the hard X-ray beamline SASE2. Its lattice had been changed significantly during the preceding half year, among other reasons to prepare it for future superconducting undulator cells, as described above. 

\begin{figure}[!htb]
   \centering
   \includegraphics*[width=.9\columnwidth]{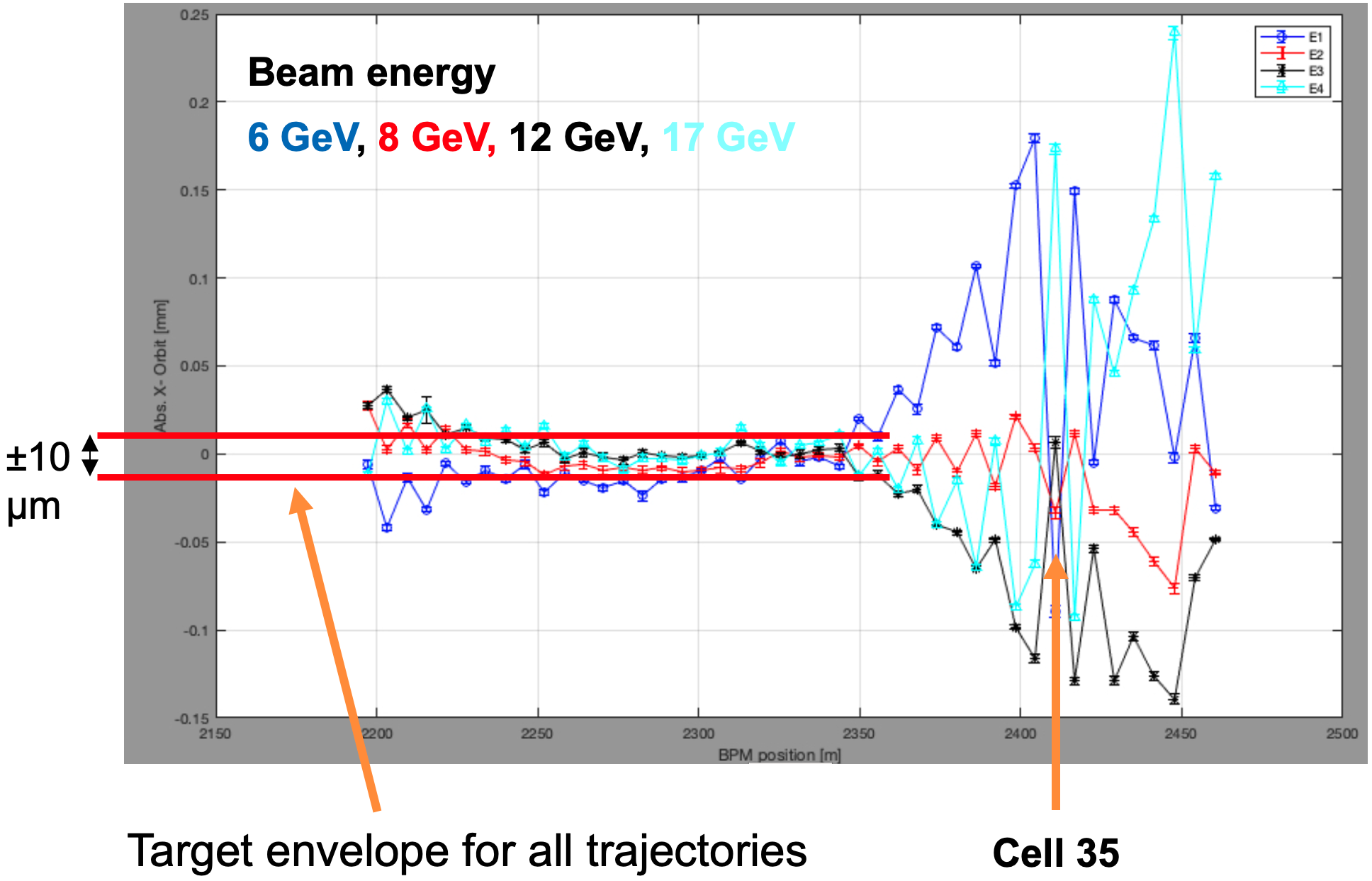}
   \caption{Electron-beam trajectories measured in the SASE2 undulator beamline during eBBA after the LIMP. The comparison of trajectories at different beam energies revealed a significant dispersion source near the end of the existing undulator section.}
   \label{fig:BBA_SA2}
\end{figure}

During commissioning, a significant source of dispersion was observed at the end of the existing undulator beamline, which could not be corrected using standard eBBA methods within the available range of the quadrupole movers. The trajectories of beams with different energies, shown in Fig.~\ref{fig:BBA_SA2}, clearly indicate the position of the dispersion source. A direct switch to the pBBA method was also not possible, since much of the spontaneous radiation from the individual cells was clipped by apertures. 

Significant misalignments were found at the end of the undulator section, and it was necessary to move intersections between undulator cells in the tunnel to resolve them. The available range of motion of the quadrupole movers is now sufficient to proceed with the full alignment procedure. To clarify the underlying issue, a complete measurement campaign in the SASE2 tunnel is planned for the 2026/2027 winter shutdown.

After the LIMP, the standard alignment procedure was applied to the EuXFEL undulator beamlines. While SASE1 and SASE3 were aligned within the usual time, SASE2 required additional work after its lattice modifications for future superconducting undulator cells. During commissioning, a significant dispersion source was found at the end of the existing undulator beamline, as indicated by the different-energy trajectories in Fig.~\ref{fig:BBA_SA2}. It could not be corrected with standard eBBA within the available quadrupole-mover range, and pBBA was initially limited by aperture clipping of spontaneous radiation. Misalignments in the new sections were corrected by moving intersections between undulator cells in the tunnel. The mover range is now sufficient to continue the full alignment procedure, and a dedicated SASE2 measurement campaign is planned for the 2026/2027 winter shutdown.

\subsection{Restart with FEL lasing}
\begin{figure}[!htb]
   \centering
  \includegraphics*[width=\columnwidth]{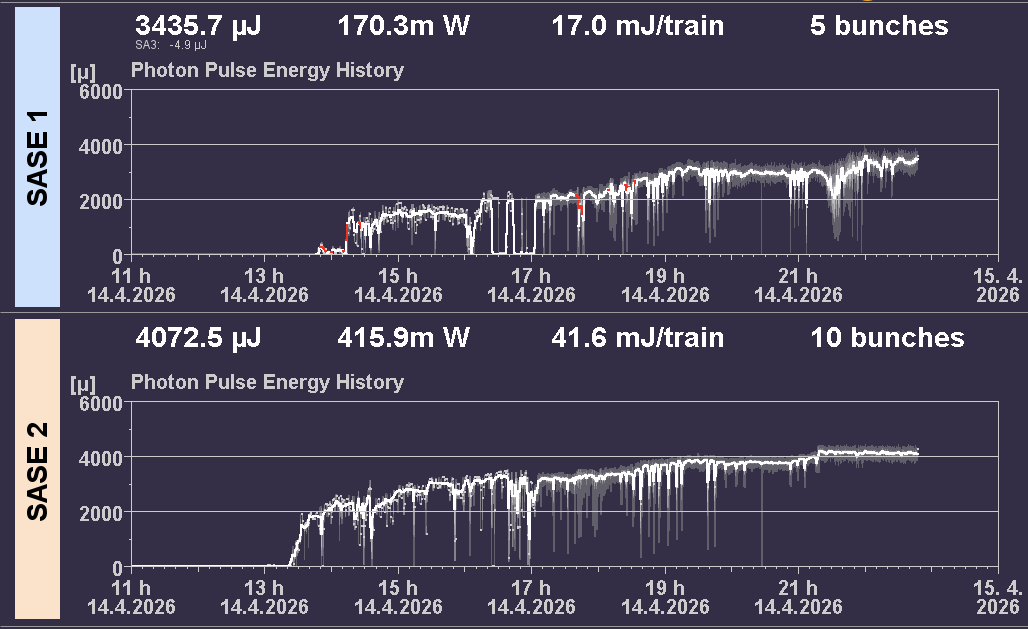}
   \caption{Photon pulse-energy evolution in SASE1 and SASE2 during the setup day before the first user run after the LIMP. Starting from first lasing, both beamlines reached multi-mJ pulse energies within a few hours, demonstrating the rapid recovery of FEL performance after the long shutdown.}
  \label{fig:xfel_sase_startup}
\end{figure}

After thorough recommissioning of the accelerator, the photon beamlines and instruments, and most of the newly installed devices, the first user run after the LIMP started as scheduled in calendar week~16 of 2026. A systematic machine setup, beginning in the injector and based on the beam-based alignment of the undulator sections, enabled good performance in all beamlines within a comparatively short time. Figure~\ref{fig:xfel_sase_startup} shows the pulse-energy development during the setup day of this user run, from first lasing to record-level performance within only a few hours. Typical FEL performance levels of the European XFEL before the shutdown are summarized in Ref.~\cite{ref:lasing-performance-fel22}.

All installations summarized in the subsection \hyperref[subsec:installation]{''What was changed''} are being commissioned as planned.

\section{CONCLUSION}
The 2025 LIMP was the most extensive intervention at the European XFEL accelerator complex since the start of user operation. It included the first warm-up and cool-down cycle of the superconducting linac, major cryogenic maintenance, the installation of the Gun~5 electron source, preparations for future superconducting undulator cells in SASE2, new diagnostics, and systems for advanced FEL operation and R\&D.
Recommissioning showed that the facility could be brought back efficiently after this major shutdown. The linac thermal cycle was completed within the expected time range, the RF system was ramped up and tuned faster than anticipated, and the superconducting linac recovered its nominal maximum beam energy of \qty{17.5}{\giga\electronvolt}. The new Gun~5 injector setup also reproduced the beam properties required, with suitable cathode quantum efficiency and emittance. 
The modified SASE2 lattice revealed an alignment issue in the XTD1 tunnel, which needed to be resolved to allow efficient operation.
Despite these challenges, FEL operation was restored in all beamlines in time for the first scheduled user run in calendar week~16 of 2026. Pulse energies quickly reached typical pre-shutdown values, and in some cases record-level performance. Overall, European XFEL returned rapidly to stable user operation with previous performance restored and new capabilities available.

\end{document}